\documentclass[final,5p,times,twocolumn,number,sort&compress,nopreprintline]{elsarticle}
\usepackage[T1]{fontenc}
\usepackage{amsmath,amssymb,graphicx,microtype}
\usepackage{xcolor}
\definecolor{inkblue}{RGB}{18,74,110}
\usepackage[colorlinks=true,linkcolor=inkblue,citecolor=inkblue,urlcolor=inkblue]{hyperref}
\journal{Physics Letters B}
\hypersetup{pdftitle={Probing non-orientable black hole spacetimes with finite-time quantum detectors},
 pdfauthor={Pongsapol Khumma, Natthaphat Lunrasri, Jaturaporn Watanakampolkij, Natthason Autthisin, Pruet Kalasuwan, Daris Samart}}

\newcommand{\dd}{\mathrm{d}}
\newcommand{\ii}{\mathrm{i}}
\newcommand{\ee}{\mathrm{e}}
\newcommand{\RP}{\mathbb{RP}}
\newcommand{\F}{\mathcal{F}}
\newcommand{\D}{\mathcal{D}}
\newcommand{\Cint}{\mathcal{C}}
\newcommand{\B}{\mathcal{B}}
\newcommand{\WB}{W_{\mathrm{B}}}
\newcommand{\abs}[1]{\lvert#1\rvert}
\begin{document}
\begin{frontmatter}
\title{Probing non-orientable black hole spacetimes with finite-time quantum detectors}
\author[a]{Pongsapol Khumma}
\ead{pongsapol.k@kkumail.com}
\author[a]{Natthaphat Lunrasri}
\ead{natthapatl@kkumail.com}
\author[a]{Jaturaporn Watanakampolkij}
\ead{jaturaporn.wa@kkumail.com}
\author[a]{Natthason Autthisin}
\ead{natthasorn\_ut@kkumail.com}
\author[b]{Pruet Kalasuwan}
\ead{pruet.k@psu.ac.th}
\author[a]{Daris Samart\corref{cor1}}
\ead{darisa@kku.ac.th}
\cortext[cor1]{Corresponding author}
\address[a]{Khon Kaen Particle Physics and Cosmology Theory Group (KKPaCT), Department of Physics, Faculty of Science, Khon Kaen University, Khon Kaen 40002, Thailand}
\address[b]{Division of Physical Science, Faculty of Science, Prince of Songkla University, Songkhla, 90110, Thailand}
\begin{abstract}
In this work, we investigate how an observer outside the horizon can detect the identification of the two exterior regions of the nonrotating BTZ black hole under an orientation-reversing isometry, which does not change the local geometry of the exterior. For a static Unruh--DeWitt detector coupled to a conformally coupled scalar field, the identification enters only through an image term of the Wightman function which depends on the sum of the two proper times. We show that the change of the excitation probability under a translation of a finite interaction in proper time vanishes identically on the BTZ black hole and isolates this term. For two successive interactions, we derive an exact relation between their interference and the single-interaction responses, so that a detector which preserves its phase remains sensitive to the identification even when each interaction alone reproduces the BTZ response. At large horizon radius $r_h$ the signal decreases as $\exp[-(p+1)\pi r_h/\ell]$ for a fixed translation, where $\ell$ is the AdS radius and $p=3/2$ ($1/2$) for Dirichlet (transparent and Neumann) boundary conditions. A translation which approaches $\pi\ell/2$ in exterior time, the light-crossing time of a quarter of the boundary circle, restores the leading dependence $\exp[-p\pi r_h/\ell]$. A single scaling function describes the crossover and yields a test of the predicted time dependence which is independent of the detector coupling at leading order.
\end{abstract}
\begin{keyword}
BTZ black hole \sep Geon \sep Non-orientable spacetime \sep Spacetime topology \sep Unruh--DeWitt detector
\end{keyword}
\end{frontmatter}
\thispagestyle{plain}

\section{Introduction}\label{sec:intro}

The Ba\~nados--Teitelboim--Zanelli (BTZ) black hole~\cite{BTZ,BHTZ} provides a simple setting in which the effect of spacetime topology on quantum fields can be studied analytically. The maximally extended nonrotating BTZ spacetime is orientable and has two exterior regions. By identifying these regions under an orientation-reversing isometry, one obtains a black hole with a single exterior, which is known as the $\RP^2$ geon~\cite{LM}. Hereafter, we refer to it as the non-orientable BTZ spacetime. Its exterior region is isometric to an exterior region of the BTZ black hole, so that no local geometric measurement performed outside the horizon can reveal the identification. In accordance with topological censorship~\cite{FSW,GSWW}, the nontrivial topology lies behind the horizon. It is therefore natural to ask how an observer confined to the exterior can distinguish the two spacetimes.

The answer lies in the state of the quantum fields. The identification maps a correlation between the two exteriors of the BTZ black hole to a correlation between early and late times in the same exterior of the quotient spacetime~\cite{LMvac,LM,LMR}. Consequently, the state induced on the quotient is not stationary, although the exterior geometry is static. In the AdS/CFT correspondence, the eternal black hole can be described in terms of two copies of a field theory~\cite{Mald}, whereas the quotient admits a description in terms of a crosscap state~\cite{GR,MR}, whose evolution in real time has recently been studied as a quench~\cite{WY}. Non-orientability was also discussed in connection with the Klein bottle partition function of the eternal black hole~\cite{Rac}. Motivated by this work, we consider a local measurement on the Lorentzian quotient of Ref.~\cite{LM}, without assuming an equivalence between the two constructions.

A natural probe of such correlations is the Unruh--DeWitt detector~\cite{Unruh}, which has been employed to investigate the topology of spacetime~\cite{Lang}. For the BTZ black hole, the response along several trajectories was calculated in Ref.~\cite{HL}. Smith and Mann~\cite{SM} showed that the transition rate of a static detector which is switched on in the asymptotic past distinguishes the BTZ black hole from its non-orientable quotient through its dependence on time, and that the difference persists at late times. For the $\RP^3$ quotient of the maximally extended Schwarzschild spacetime, the contribution of the identification to the response of a detector with Gaussian switching was found to be largest when the interaction is centred on the surface of time symmetry~\cite{Ng2017}. More recently, this late-time behaviour was analysed in Ref.~\cite{BLM}, where it was traced to the isometries broken by the identification, and a detector falling through the horizon was considered in Ref.~\cite{deep}. Moreover, the correlations accessible to two detectors have been studied by means of entanglement harvesting~\cite{harvest,HDM}, where the difference between the two spacetimes was found to decrease with the black hole mass~\cite{HDM}.

In these studies the detector is used in one of two ways. Either it remains switched on from the asymptotic past, and the identification appears in the time dependence of the transition rate. Or it interacts for a finite time, and the contribution of the identification is obtained by comparison with the response on the BTZ black hole. The dependence on the size of the black hole has been examined for selected values of the mass. Two questions then arise naturally. The first one is which quantity, measured in the quotient spacetime alone by a detector with a finite interaction time, isolates the contribution of the identification. The second one is how this quantity depends on the horizon radius and, in particular, how long one has to observe the system as the black hole becomes large.

In this work, we address these questions for a static detector which interacts with a conformally coupled scalar field for a finite time. The observable we consider is the change of the excitation probability when the same interaction is translated in proper time. Since the Hartle--Hawking state of the BTZ black hole is stationary, this difference vanishes identically on the BTZ black hole, and a nonzero value is entirely due to the image term of the two-point function. We then allow the detector to interact twice with the field and to evolve freely between the two interactions. By varying the separation of the interactions one can probe the two-point function~\cite{pulse}. Here we vary also their mean time.

Our main results are as follows. Firstly, we derive an exact relation between the interference of the two interactions and the mean-time difference of the single-interaction responses. It is the counterpart, for interactions of finite duration, of the persistent late-time signal of Refs.~\cite{SM,BLM}. Secondly, we determine analytically the dependence of the signal on the horizon radius. A fixed translation removes not only the stationary background but also the leading image contribution, whereas the leading dependence is recovered for a translation which approaches $\pi\ell/2$ in exterior time. Thirdly, the crossover between these two regimes is described by a single scaling function, which provides a test of the predicted time dependence independent of the detector coupling.

This paper is organized as follows. In Sec.~\ref{sec:quotient}, we review the non-orientable BTZ spacetime and construct the two-point function along the trajectory of a static observer. In Sec.~\ref{sec:detector}, we define the observable and derive the interference relation. In Sec.~\ref{sec:scaling}, we determine its dependence on the horizon radius. The numerical results and their implications are discussed in Sec.~\ref{sec:numerics}, and we conclude in Sec.~\ref{sec:conclusions}. The numerical method is described in \ref{app:numerics}. Throughout this work, we use $\hbar=c_{\rm light}=k_{\rm B}=1$ and the metric signature $(-,+,+)$.

\section[Non-orientable BTZ spacetime and quantum field correlations]{Non-orientable BTZ spacetime and\\ quantum field correlations}\label{sec:quotient}

In this section, we fix the notation and derive the two-point function which determines the response of the detector. We start with the line element of the nonrotating BTZ black hole,
\begin{equation}
 \dd s^2=-f(r)\,\dd t^2+\frac{\dd r^2}{f(r)}+r^2\dd\phi^2,
 \qquad f(r)=\frac{r^2-r_h^2}{\ell^2},
 \label{eq:metric}
\end{equation}
where $\ell$ is the AdS radius, $r_h>0$ and $\phi\sim\phi+2\pi$. With the surface gravity $\kappa=r_h/\ell^2$ and $r_*=(2\kappa)^{-1}\ln[(r-r_h)/(r+r_h)]$, we introduce $U=-\exp[-\kappa(t-r_*)]$ and $V=\exp[\kappa(t+r_*)]$. Using $UV=-(r-r_h)/(r+r_h)$, we obtain
\begin{equation}
 \dd s^2=\frac{-4\ell^2\dd U\dd V+r_h^2(1-UV)^2\dd\phi^2}
 {(1+UV)^2}.
 \label{eq:kruskal}
\end{equation}
Equation~\eqref{eq:kruskal} is invariant under the identification~\cite{LM}
\begin{equation}
 J:(U,V,\phi)\longmapsto(V,U,\phi+\pi).
 \label{eq:J}
\end{equation}
Since $J^2$ shifts $\phi$ by $2\pi$, $J$ generates a $\mathbb Z_2$ action without fixed points, so that the quotient $\mathcal M_{\rm NO}=\mathcal M_{\rm BTZ}/\langle J\rangle$ is a smooth spacetime.

Two properties of $J$ are essential for what follows. On the one hand, $J$ leaves $T_K=(V+U)/2$ unchanged and reverses the sign of $X_K=(V-U)/2$. Thus the quotient spacetime is time-orientable, although transport around a noncontractible loop reverses the spatial orientation, and the surface of time symmetry $T_K=0$ has the topology of a M\"obius strip without its boundary. On the other hand, the Killing vector $\kappa(V\partial_V-U\partial_U)$, which generates the translations of $t$ in the exterior, changes sign under $J$. The exterior of the quotient is therefore static, whereas the Killing vector does not extend to a globally defined vector field. As a result, the surface $T_K=0$ singles out a preferred instant of the exterior time, which is the geometric origin of the time dependence of the detector response.

We consider an observer at $r=R>r_h$ and $\phi=\phi_0$, and choose $\tau=0$ on the above surface. The proper time is $\tau=\sqrt{f(R)}\,t$. We define
\begin{equation}
 h=\frac{r_h}{\ell},\qquad A=\frac{R^2}{r_h^2},\qquad
 b=\frac{\kappa}{\sqrt{f(R)}}=\frac{1}{\ell\sqrt{A-1}} .
 \label{eq:scales}
\end{equation}
The local BTZ temperature is $T_{\rm loc}=b/(2\pi)$. It is worth noting that in varying $h$ at fixed $A$ and $\ell$ we keep both the local temperature and the proper distance $\ell\,\operatorname{arcosh}\sqrt A$ from the horizon fixed, so that the dependence on $h$ obtained in Sec.~\ref{sec:scaling} is a consequence of the identification alone.

Let $\Phi_{\rm B}$ be a massless conformally coupled scalar field on the BTZ spacetime. It satisfies $\Box\Phi_{\rm B}=m^2\Phi_{\rm B}$ with $m^2\ell^2=-3/4$, since the conformal coupling $1/8$ to the Ricci scalar $-6/\ell^2$ acts as a mass term. We employ the BTZ Hartle--Hawking state induced from the AdS vacuum~\cite{LO,Steif}. Since the two-point function is invariant under the simultaneous action of $J$ on both arguments, we can construct the field on the quotient by the method of images~\cite{LMvac,LM},
\begin{equation}
 \Phi_\eta(x)=\frac{\Phi_{\rm B}(x)+\eta\Phi_{\rm B}(Jx)}{\sqrt 2},
 \qquad \eta=\pm1.
 \label{eq:project}
\end{equation}
Here $\eta=1$ and $-1$ correspond to the ordinary and twisted fields, respectively. They satisfy $\Phi_\eta(Jx)=\eta\Phi_\eta(x)$, so that the twisted field changes sign under the orientation-reversing map and behaves as a pseudoscalar on the quotient. Along the trajectory of the observer, with $s=\tau-\tau'$ and $v=\tau+\tau'$, the two-point function becomes
\begin{equation}
 W_\eta(\tau,\tau')=\WB(s)+\eta I_h(v).
 \label{eq:W}
\end{equation}
Equation~\eqref{eq:W} is the starting point of our analysis. The stationary term $\WB(s)$ is the two-point function on the BTZ black hole and is common to both spacetimes. The identification enters only through the topological image term $\eta I_h(v)$. It is the exchange of the two exteriors, and not the reversal of the orientation as such, which gives rise to this term. In fact an analogous time dependence occurs for the $\RP^3$ quotient of the Schwarzschild spacetime, which is orientable~\cite{LMvac,Ng2017}. In the present case the non-orientability is reflected in the twisted sector.

To see why the image term depends on the sum of the proper times, we write the exterior orbit in the AdS embedding space with metric $\operatorname{diag}(-,+,-,+)$ as
\begin{align}
 (T_1,X_1)&=\ell\sqrt{A-1}\,(\sinh b\tau,\cosh b\tau),\notag\\
 (T_2,X_2)&=\ell\sqrt A\,(\cosh h\phi,\sinh h\phi).
 \label{eq:embed}
\end{align}
For two points $X$ and $X'$, the dimensionless chordal separation is $-1-X\cdot X'/\ell^2$. Under $J$, $X_1'$ changes sign and $\phi'$ increases by $\pi$. In terms of the Killing time, the image of the event at $t'$ is thus located in the second exterior region at $-t'$, which replaces $\tau-\tau'$ by $\tau+\tau'$. Including the angular identifications $\phi'\to\phi'+2\pi n$, we obtain for the direct and image contributions, respectively,
\begin{align}
 D_n(s)&=A\cosh(2\pi nh)-1-(A-1)\cosh(bs),\notag\\
 \bar D_n(v)&=A\cosh[(2n+1)\pi h]-1+(A-1)\cosh(bv).
 \label{eq:D}
\end{align}
By introducing
\begin{equation}
 K_\zeta(D)=\frac{1}{\sqrt D}-\frac{\zeta}{\sqrt{D+2}},
 \qquad C_0=\frac{1}{4\pi\sqrt2\,\ell},
 \label{eq:kernel}
\end{equation}
we can write the Wightman function in terms of the image sums~\cite{LO,HL,SM}
\begin{align}
 \WB(s)&=C_0\sum_{n\in\mathbb Z}K_\zeta\big(D_n(s-\ii0)\big),\notag\\
 I_h(v)&=2C_0\sum_{n=0}^\infty K_\zeta\big(\bar D_n(v)\big).
 \label{eq:images}
\end{align}
Here $\zeta=1,0,-1$ denote the Dirichlet, transparent and Neumann boundary conditions at the AdS boundary, respectively, of which the second is not a reflecting condition. The prescription in the first term is the boundary value from negative imaginary proper time, which defines the singular terms as distributions, and in the second term we have combined $n$ and $-n-1$.

Before proceeding further, we note some properties of the image term. We observe that
\begin{equation}
 \bar D_n(v)\ge A(\cosh\pi h-1)+2(A-1)>0,
\end{equation}
and hence $I_h$ is real, smooth and even. Moreover, $I_h$ decreases with $|v|$, so that the image contribution is largest for two events placed symmetrically about $\tau=0$, for which it is independent of the time elapsed between them. Of particular interest is the relation $1+\bar D_n=\cosh(\rho_n/\ell)$, where $\rho_n$ is the length of the spacelike geodesic which joins the event at $\tau$ to the $n$-th image of the event at $\tau'$. For $n=0$ and $\tau=\tau'=0$ we have
\begin{align}
 \cosh\frac{\rho_0}{\ell}&=A\cosh\pi h+A-1,\notag\\
 \rho_0&\simeq\pi r_h+\ell\ln A\qquad(h\gg1).
 \label{eq:geodesic}
\end{align}
The first term is half the circumference of the horizon. In other words, the image term measures a correlation over a distance which grows linearly with the horizon radius, and we expect it to decrease exponentially with $h$.

\section{Detector response and the mean-time difference}\label{sec:detector}

\subsection{Single interaction and the observable}\label{sec:single}

We consider a two-level system initially in its ground state with an energy gap $\Omega>0$. In the interaction picture the Hamiltonian is given by
\begin{equation}
 H_{\rm int}(\tau)=\lambda\chi(\tau)
 \big(\sigma^+\ee^{\ii\Omega\tau}+\sigma^-\ee^{-\ii\Omega\tau}\big)
 \Phi_\eta(x(\tau)),
\end{equation}
where $\chi$ is a real switching function and $\sigma^\pm$ are the raising and lowering operators. By employing time-dependent perturbation theory, we obtain the excitation probability~\cite{Satz,dim,HL}
\begin{align}
 P_\eta[\chi]&=\lambda^2\F_\eta[\chi]+O(\lambda^4),\notag\\
 \F_\eta[\chi]&=\int_{\mathbb R^2}\dd\tau\,\dd\tau'\,
 \chi(\tau)\chi(\tau')\ee^{-\ii\Omega s}W_\eta(\tau,\tau').
 \label{eq:response}
\end{align}
The response function $\F_\eta$ has dimensions of length and $\lambda$ has dimensions of inverse square root of length. Each probability refers to an ensemble of identical detectors, for instance at different angles on the circle $r=R$, each of which is used once.

Let us first consider a single interaction described by $g_a(\tau)=g(\tau-a)$, where $g$ is smooth, real and even, and $a$ is the mean time of the interaction. We use a compact pulse or a Gaussian. Substituting $\tau=a+x$ and $\tau'=a+y$ into Eq.~\eqref{eq:response} and interchanging $x$ and $y$ in the imaginary part, we obtain
\begin{align}
 S_\eta(a)&\equiv\F_\eta[g_a]=\B_g(0)+\eta H_g(a),\label{eq:single}\\
 H_g(a)&=\int_{\mathbb R^2}\dd x\,\dd y\,g(x)g(y)
 \cos[\Omega(x-y)]\,I_h(2a+x+y).
 \label{eq:H}
\end{align}
Here $\B_g(0)$ is the response on the BTZ black hole, which does not depend on $a$ because the Hartle--Hawking state is stationary. The function $H_g(a)$ is the contribution of the identification and satisfies $H_g(-a)=H_g(a)$. For $g(x)=\exp[-x^2/(2\sigma^2)]$, the integration over $x-y$ can be performed analytically. With $u=a+(x+y)/2$ we have
\begin{equation}
 H_g(a)=2\sqrt{\pi}\sigma\,\ee^{-\sigma^2\Omega^2}
 \int_{\mathbb R}\dd u\,\ee^{-(u-a)^2/\sigma^2}I_h(2u).
 \label{eq:gauss}
\end{equation}
Thus a scan in $a$ gives the image contribution averaged over a time interval of order $\sigma$, and $H_g(a)$ decreases monotonically with $|a|$. A dependence of this kind was found for the $\RP^3$ quotient in Ref.~\cite{Ng2017}, and the value at $a=0$ enters the analysis of Ref.~\cite{HDM}.

Equation~\eqref{eq:single} suggests the following measurement. We perform the same interaction at the mean times $0$ and $c$ and take the difference of the two excitation probabilities,
\begin{align}
 \Delta P_\eta(c)&\equiv P_\eta[g_0]-P_\eta[g_c]
 =\eta\lambda^2\Delta_g(c)+O(\lambda^4),\notag\\
 \Delta_g(c)&\equiv H_g(0)-H_g(c).
 \label{eq:signal}
\end{align}
The mean-time difference $\Delta_g(c)$ is the main observable of the present work. Its advantage is that the BTZ response $\B_g(0)$ cancels identically. Hence $\Delta P_\eta(c)$ vanishes on the BTZ black hole for any pulse shape, energy gap and boundary condition. This holds to all orders in $\lambda$, since the Hartle--Hawking state and the trajectory are stationary. On the quotient, a nonzero value shows that the state is not stationary, which for the state considered here is entirely due to the identification. The cancellation is important because the $n=0$ term of $\WB$ in Eq.~\eqref{eq:images} is independent of $h$ at fixed $A$, whereas the image term decreases exponentially with $h$. A direct comparison of $S_\eta(a)$ with the BTZ response would then require the latter to an exponentially high relative accuracy. In addition, the sign of $\Delta P_\eta(c)$ distinguishes the ordinary from the twisted field, since $\Delta_g(c)>0$ for a Gaussian pulse. The instant $\tau=0$ is not known to the observer in advance, but it can be located by a scan of the mean time, since $H_g(-a)=H_g(a)$. The remaining question is how large the translation $c$ has to be, which we will answer in Sec.~\ref{sec:scaling}.

\subsection{Two interactions and the interference relation}\label{sec:two}

A single interaction is sensitive to the identification only if it takes place sufficiently close to $\tau=0$. It is therefore of interest to ask whether the correlation between early and late times can be probed directly. To this end, we allow the detector to interact twice with the field without measuring its energy between the two interactions. We take
\begin{equation}
 \chi_{a,T}=g_{a+T}+g_{a-T},\qquad T\geq0 .
 \label{eq:pair}
\end{equation}
The mean time and the separation are $a$ and $2T$, respectively. Following Ref.~\cite{pulse}, we extract the interference term by subtracting the two individual responses,
\begin{equation}
 \Cint_\eta(a,T)=\F_\eta[\chi_{a,T}]-S_\eta(a+T)-S_\eta(a-T).
 \label{eq:cross}
\end{equation}
In the first mixed term we put $\tau=a+T+x$ and $\tau'=a-T+y$, so that
\begin{equation}
 s=2T+x-y,\qquad v=2a+x+y .
 \label{eq:times}
\end{equation}
The second mixed term is the complex conjugate of the first one. The stationary contribution to their sum is $2\B_g(T)$, where
\begin{align}
 \B_g(T)&=\operatorname{Re}\int_{\mathbb R^2}\dd x\,\dd y\,g(x)g(y)
 \ee^{-\ii\Omega(2T+x-y)}\notag\\
 &\hspace{32mm}\times\WB(2T+x-y).
 \label{eq:B}
\end{align}
In the image term the integrand proportional to $\sin[\Omega(x-y)]$ is odd under $x\leftrightarrow y$. We therefore find
\begin{equation}
 \Cint_\eta(a,T)=2\B_g(T)+2\eta H_g(a)\cos(2\Omega T).
 \label{eq:factor}
\end{equation}
Notice that the image term depends on the mean time through the same function $H_g(a)$ as the single-interaction response, while the separation enters only through the phase $2\Omega T$ accumulated by the free detector, because $v$ in Eq.~\eqref{eq:times} does not involve $T$. Put differently, the early pulse is correlated with the image of the late one irrespective of the time elapsed between them.

Translating both pulses by $c$ at fixed $T$ changes the image term but leaves $\B_g(T)$ unchanged. Taking the difference yields
\begin{align}
 \D_\eta(c,T)&\equiv\Cint_\eta(0,T)-\Cint_\eta(c,T)\notag\\
 &=2\eta\,\Delta_g(c)\cos(2\Omega T).
 \label{eq:contrast}
\end{align}
More importantly, using Eq.~\eqref{eq:single}, we can express the result entirely in terms of detector responses,
\begin{equation}
 \D_\eta(c,T)=2[S_\eta(0)-S_\eta(c)]\cos(2\Omega T).
 \label{eq:consistency}
\end{equation}
Equations~\eqref{eq:factor} and \eqref{eq:consistency} constitute the first main result of this work. They are exact relations between the response functions at the order considered, which are valid for finite pulse widths, even if the pulses overlap. A stationary state gives a vanishing difference on each side of Eq.~\eqref{eq:consistency}.

To appreciate its content, we exclude any interaction near $\tau=0$. Let $g$ vanish for $|x|\geq w$ and take $T>w+|c|$. Both pairs are then switched off for $|\tau|<T-w-|c|$. For $n\geq0$, Eq.~\eqref{eq:D} implies
\begin{equation}
 \bar D_n(v)\geq \frac{A-1}{2}\,\ee^{(2n+1)\pi h}.
 \label{eq:bound}
\end{equation}
Indeed, with $z=(2n+1)\pi h$, the difference between the left and right sides is bounded below by $\cosh z-1$. Since $K_\zeta(D)\leq2/\sqrt D$ for $D>0$, the resulting geometric series converges uniformly in $v$, and each term tends to zero as $|v|\to\infty$. By dominated convergence we obtain
\begin{equation}
 \lim_{T\to\infty}S_\eta(a\pm T)=\B_g(0)
 \qquad (a\ \text{fixed}).
 \label{eq:late}
\end{equation}
The limiting response is that of a finite interaction on the BTZ black hole, in accordance with the expectation expressed for the $\RP^3$ quotient in Ref.~\cite{LMvac}, whereas a thermal transition rate involves a separate limit of long interaction duration~\cite{wait}. On the other hand, for $T_m=m\pi/(2\Omega)>w+|c|$ with integer $m$, Eq.~\eqref{eq:consistency} gives
\begin{equation}
 \D_\eta(c,T_m)=2(-1)^m[S_\eta(0)-S_\eta(c)] .
 \label{eq:extrema}
\end{equation}
Thus a detector which maintains its phase between the pulses retains a finite interference amplitude at fixed $h$ and generic $c$, even when either pulse alone gives the BTZ response to arbitrary accuracy. In this arrangement the two pulses lie on opposite sides of $\tau=0$, and their mean time must remain within the range of $H_g$. An observer who begins to measure only at late times finds a stationary response in both protocols, as noted for a single interaction in Ref.~\cite{Ng2017}. Equation~\eqref{eq:extrema} is the counterpart, for interactions of finite duration, of the non-decaying late-time contribution to the transition rate of a detector which is switched on in the asymptotic past~\cite{SM,BLM}. Indeed, for sharp switching the image term of Eq.~\eqref{eq:W} contributes $2\eta\lambda^2\tilde I_h(\Omega)\cos(2\Omega\tau)$ to this rate at late times, where $\tilde I_h(\Omega)=\int\dd v\,\cos(\Omega v)I_h(v)$, with the same frequency as the interference term in Eq.~\eqref{eq:factor}.

\subsection{Example and the role of the single-pulse responses}\label{sec:example}

\begin{figure}[t]
\centering
\includegraphics[width=.99\columnwidth]{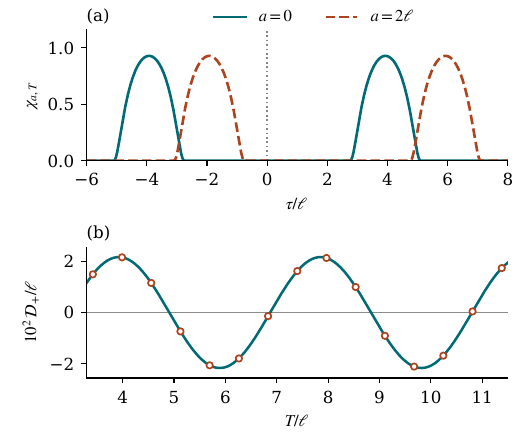}
\caption{(a) Two compact pulses with $T=\pi/\Omega$ and mean time $a=0$ (solid) or $2\ell$ (dashed). (b) Interference difference from Eq.~\eqref{eq:consistency} at $c=2\ell$ for the ordinary field. Circles show the direct numerical integration of the mixed terms. Here $h=0.5$, $A=2$, $\zeta=1$, $\sigma/\ell=0.6$ and $\Omega\ell=0.8$.}
\label{fig:compact}
\end{figure}

As an illustration, we consider the smooth pulse
\begin{equation}
 g(x)=
 \begin{cases}
 N_w\exp[-1/(1-x^2/w^2)],&\abs{x}<w,\\
 0,&\abs{x}\geq w .
 \end{cases}
 \label{eq:bump}
\end{equation}
We choose $N_w$ and $w$ such that $\int g^2\,\dd x=\sqrt{\pi}\sigma$ and $\int x^2g^2\,\dd x/\int g^2\,\dd x=\sigma^2/2$, as for the Gaussian pulse. For $\sigma=0.6\ell$ we find $N_w=2.52688$ and $w=1.25148\ell$. With $h=0.5$, $A=2$, $\zeta=1$ and $\Omega\ell=0.8$, we obtain $H_g(0)/\ell=0.0123364$ and $H_g(2\ell)/\ell=0.00152321$. The maximum of $|\D_\eta|/\ell$ is consequently $0.0216264$ for $c=2\ell$. Figure~\ref{fig:compact} shows the two switching functions and the resulting interference as a function of $T$. The amplitude of the oscillation does not decrease with the separation, in agreement with Eq.~\eqref{eq:extrema}.

According to Eq.~\eqref{eq:cross}, a measurement of $\D_\eta$ requires the single-pulse responses in addition to the pair responses. It is of interest to ask whether one can dispense with them. We define $Q_\eta(c,T)=\F_\eta[\chi_{0,T}]-\F_\eta[\chi_{c,T}]$. From Eqs.~\eqref{eq:single} and \eqref{eq:cross} the error in replacing $\D_\eta$ by $Q_\eta$ is
\begin{equation}
 Q_\eta-\D_\eta=\eta\sum_{\epsilon=\pm1}
 [H_g(\epsilon T)-H_g(c+\epsilon T)] .
 \label{eq:residual}
\end{equation}
For $d=T-|c|-w>0$ each argument of $I_h$ in this expression has absolute value at least $2d$. Making use of the monotonicity of $I_h$ and writing $\|g\|_1=\int|g(x)|\,\dd x$, we obtain $\abs{Q_\eta-\D_\eta}\leq4\|g\|_1^2I_h(2d)$. This bound controls the absolute error at fixed $h$. Whether the error is small compared with the signal when $h$ increases is examined in Sec.~\ref{sec:pairlarge}.

\section[Horizon-radius dependence and observation-time scaling]{Horizon-radius dependence and\\ observation-time scaling}\label{sec:scaling}

The relations obtained in Sec.~\ref{sec:detector} hold for any horizon radius. We now determine the dependence of $\Delta_g(c)$ on $h$ for a large black hole, keeping $A$, $\ell$, $g$ and $\Omega$ fixed. The result depends crucially on how the translation $c$ is chosen.

\subsection{Fixed translation}\label{sec:fixed}

Expanding Eq.~\eqref{eq:kernel} at large $D$, we find $K_\zeta(D)=k_pD^{-p}[1+O(D^{-1})]$, where
\begin{equation}
 (p,k_p)=
 \begin{cases}
 (3/2,1),&\zeta=1,\\
 (1/2,1-\zeta),&\zeta=0,-1 .
 \end{cases}
 \label{eq:p}
\end{equation}
For Dirichlet conditions the two terms of order $D^{-1/2}$ cancel. The two values of $p$ are the roots of $p(p-2)=m^2\ell^2=-3/4$, i.e. the fall-off exponents of the field at the AdS boundary, which become the scaling dimensions of the dual operator in the AdS/CFT correspondence. In view of Eq.~\eqref{eq:geodesic}, the correlation between the detector and its image decreases as $\exp(-p\rho_0/\ell)$. More generally, for a scalar field with $m^2\ell^2=\Delta(\Delta-2)$ the kernel $K_\zeta(D)$ is replaced by $\sqrt2\,\ee^{-(\Delta-1)\rho/\ell}/\sinh(\rho/\ell)$ with $\cosh(\rho/\ell)=1+D$. It reduces to $K_{\pm1}$ for $\Delta=3/2$ and $1/2$ and decreases as $D^{-\Delta}$, and the results of this section then hold with $p$ replaced by $\Delta$, as we have verified numerically for $\Delta=1$, $2$ and $3$.

The above cancellation occurs in the propagator itself. A second cancellation occurs when we take the difference of detector responses. To show this explicitly, we introduce
\begin{align}
 X_h&=\tfrac A2\ee^{\pi h},\qquad
 L_p=2C_0 k_p X_h^{-p},\notag\\
 G(z)&=\int_{\mathbb R}\dd x\,g(x)\ee^{-\ii zx}.
 \label{eq:scale}
\end{align}
The first pair of images has
\begin{equation}
 \bar D_0(v)=X_h-1+(A-1)\cosh(bv)+\tfrac A2\ee^{-\pi h}.
 \label{eq:pairlarge}
\end{equation}
It follows from Eq.~\eqref{eq:bound} that all higher pairs together give a contribution of relative order $O(\ee^{-2p\pi h})$ on the scale $L_p$. For fixed $a$, the first term in Eq.~\eqref{eq:pairlarge} dominates and we obtain
\begin{equation}
 H_g(a)=L_p\left[|G(\Omega)|^2+O(\ee^{-\pi h})\right].
 \label{eq:level}
\end{equation}
The scale $L_p\propto\ee^{-p\pi h}$ quantifies the decrease of the image contribution with the black hole mass which was found numerically in Ref.~\cite{HDM}. The key point is that the coefficient of $L_p$ is independent of $a$, because for a fixed mean time the temporal part of Eq.~\eqref{eq:pairlarge} is negligible compared with the angular part $X_h$. As a result, the leading image contribution is constant in the mean time and cancels in $\Delta_g(c)$, in the same way as the BTZ response.

The first time-dependent term in $I_h(v)/L_p$ is $-p(A-1)\cosh(bv)/X_h$. The terms of the same order which are independent of $v$ drop out of $\Delta_g$. To integrate the remaining term, we use
\begin{align}
 &\int\dd x\,\dd y\,g(x)g(y)\cos[\Omega(x-y)]\notag\\
 &\quad\times\cosh[b(2a+x+y)]
 =\cosh(2ba)|G(\Omega+\ii b)|^2 .
 \label{eq:moment}
\end{align}
In fact the two exponentials of $b(x+y)$ give the same integral by the evenness of $g$. We then arrive at
\begin{align}
 \Delta_g(c)&=L_p\frac{p(A-1)}{X_h}
 [\cosh(2bc)-1]\notag\\
 &\quad\times|G(\Omega+\ii b)|^2+O(L_p\ee^{-2\pi h}).
 \label{eq:fixed}
\end{align}
For fixed $c$ the expansion under the integral is justified by the finite exponential moments of the two pulses considered here, and the quadratic remainder is bounded after integration by a constant times $X_h^{-2}$. Equation~\eqref{eq:fixed} shows that the subtraction costs a factor $\ee^{-\pi h}$ for either value of $p$. For Dirichlet boundary conditions the mean-time difference thus decreases as $\ee^{-5\pi h/2}$, whereas the image contribution itself decreases only as $\ee^{-3\pi h/2}$.

\subsection{Crossover time and scaling function}\label{sec:crossover}

The above result suggests that the translation should increase with the horizon radius. In order to retain the leading term we require the temporal and angular terms of Eq.~\eqref{eq:pairlarge} to be of the same order. Equating their growing exponentials gives
\begin{align}
 2bc_*&=\pi h+\ln\frac{A}{A-1},\notag\\
 \frac{c_*}{\sqrt{f(R)}}&=\frac{\pi\ell}{2}
 +\frac{\ell}{2h}\ln\frac{A}{A-1}.
 \label{eq:star}
\end{align}
Equation~\eqref{eq:star} defines a crossover scale and not an optimum, which would depend on the available observation and coherence times. The proper time $c_*$ increases linearly with $h$, whereas the exterior time approaches $\pi\ell/2$ and becomes independent of the horizon radius. For $A\to\infty$ the ratio $\bar D_n/A$ reduces to $\cosh[(2n+1)\pi h]+\cosh[\kappa(t+t')]$, which is the combination that determines the boundary two-point function on the quotient spacetime~\cite{LMR}. It follows from the thermal correlator between two points with angular separation $\pi$ and time separation $t+t'$ by shifting the latter by $\ii\beta/2$ with $\beta=2\pi/\kappa$, as for correlators between the two sides of the eternal black hole~\cite{Mald}. On the boundary, with metric $-\dd t^2+\ell^2\dd\phi^2$, this separation is null for $t+t'=\pi\ell$. The crossover is thus the light cone of the image point, displaced into complex time, and the finite radial position of the observer adds the logarithmic term. Likewise, $\ee^{-p\pi h}=\exp[-2\pi p(\pi\ell)/\beta]$ is the thermal screening of the correlation over half of the boundary circle. The decay of the image contribution beyond this time, and the time after which it is negligible, were discussed for the boundary two-point function in Ref.~\cite{GR}.

\begin{figure*}[t]
\centering
\includegraphics[width=.99\textwidth]{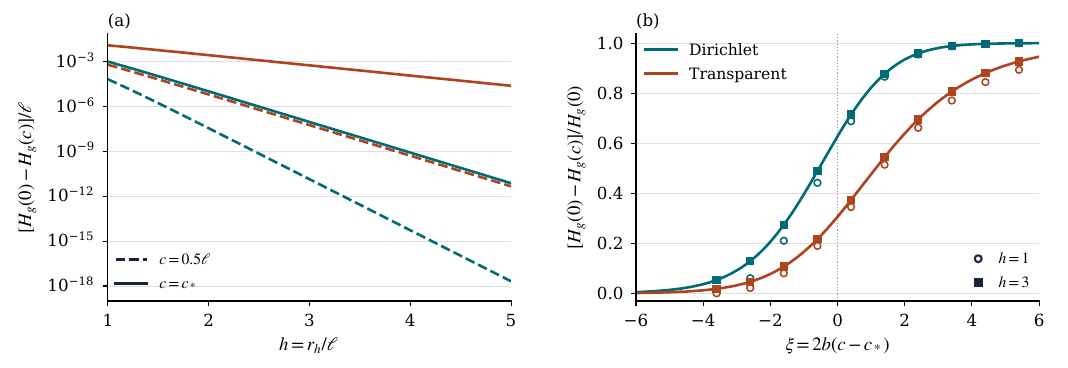}
\caption{(a) Mean-time difference $\Delta_g(c)=H_g(0)-H_g(c)$ for a Gaussian pulse at $c=0.5\ell$ (dashed) and $c=c_*$ (solid). (b) Equation~\eqref{eq:Fgauss} (curves) and the image sum at $h=1$ (circles) and $3$ (squares). Teal and orange denote Dirichlet and transparent conditions, respectively. We use $A=2$, $\sigma/\ell=0.6$ and $\Omega\ell=0.8$.}
\label{fig:radius}
\end{figure*}

For $c=\alpha c_*$ with fixed $0<\alpha<1$, expanding in $\ee^{-(1-\alpha)\pi h}$ as in Eq.~\eqref{eq:fixed} gives, for $G(\Omega+\ii b)\neq0$,
\begin{equation}
 \Delta_g(\alpha c_*)\ \propto\ \ee^{-(p+1-\alpha)\pi h}.
 \label{eq:alpha}
\end{equation}
The exponent thus interpolates between $p+1$ and $p$. At $\alpha=1$ the expansion fails. We put $c=c_*+\xi/(2b)$ and keep $\xi$ finite. For $v=2c+x+y$ the ratio $\bar D_0(v)/X_h$ tends to $1+\exp[\xi+b(x+y)]$. Equations~\eqref{eq:H} and \eqref{eq:bound} now give
\begin{align}
 \lim_{h\to\infty}\frac{\Delta_g(c)}{L_p}
 &=\mathcal M_{g,p}(\xi),\notag\\
 \mathcal M_{g,p}(\xi)&=\int\dd x\,\dd y\,g(x)g(y)\cos[\Omega(x-y)]\notag\\
 &\quad\times\left[1-(1+\ee^{\xi+b(x+y)})^{-p}\right].
 \label{eq:M}
\end{align}
The normalized result for $G(\Omega)\ne0$ reads
\begin{equation}
 \lim_{h\to\infty}\frac{\Delta_g(c)}{H_g(0)}
 =F_{g,p}(\xi)\equiv\frac{\mathcal M_{g,p}(\xi)}{|G(\Omega)|^2}.
 \label{eq:F}
\end{equation}
For a Gaussian pulse, integration over the time difference yields
\begin{equation}
 F_{g,p}(\xi)=1-\frac{1}{\sqrt\pi}
 \int_{-\infty}^{\infty}\frac{\ee^{-z^2}\,\dd z}
 {(1+\ee^{\xi+2b\sigma z})^p}.
 \label{eq:Fgauss}
\end{equation}
In this case the gap dependence cancels in the ratio. The function $F_{g,p}$, which is displayed in Fig.~\ref{fig:radius}(b), increases from zero to unity as $\xi$ increases from $-\infty$ to $+\infty$. In the limit $b\sigma\to0$ we obtain $F_{g,p}(0)=1-2^{-p}$. For a compact pulse the cosine in Eq.~\eqref{eq:M} need not have a definite sign.

Equations~\eqref{eq:fixed}, \eqref{eq:star} and \eqref{eq:F} constitute the second main result of this work, and they have a simple interpretation. By Eq.~\eqref{eq:signal}, Eq.~\eqref{eq:F} is equivalent to $H_g(c)/H_g(0)\to1-F_{g,p}(\xi)$. For a large black hole the image contribution to the response is thus constant for mean times well below $c_*$ and disappears within a proper-time interval of order $1/b$ around $c_*$. A translation by a fixed $c$ compares two points on this plateau and gives the doubly suppressed result in Eq.~\eqref{eq:fixed}, whereas a translation by $c\gtrsim c_*$ recovers the fraction $F_{g,p}(\xi)$ of $H_g(0)$. In terms of the exterior time, the leading image contribution is present in a single short interaction only for $|t|\lesssim\pi\ell/2$, whatever the size of the black hole.

\subsection{Pair measurement at large horizon radius}\label{sec:pairlarge}

We are now in a position to return to Eq.~\eqref{eq:residual}. For $c=c_*$ and $T=q c_*$ with fixed $q>1$, the terms $H_g(T)$ and $H_g(T+c_*)$ vanish relative to $H_g(0)$ in the large-$h$ limit. The remaining term samples $T-c_*=(q-1)c_*$. Consequently, for $G(\Omega)\ne0$,
\begin{equation}
 \lim_{h\to\infty}\frac{Q_\eta-\D_\eta}{\eta H_g(0)}
 =\begin{cases}
 -1,&1<q<2,\\
 F_{g,p}(0)-1,&q=2,\\
 0,&q>2 .
 \end{cases}
 \label{eq:bias}
\end{equation}
Even when both pulses are well separated from $\tau=0$, one of them can still lie on the plateau and sample the leading image contribution. It follows that the single-pulse responses can be omitted only for $q>2$.

Interestingly, one can test this result without measuring $H_g(0)$ separately. We form the ratio
\begin{align}
 \mathcal R_\eta(c,T)
 &=\frac{Q_\eta(c,T)-\D_\eta(c,T)}{S_\eta(0)-S_\eta(c)}\notag\\
 &=\frac{Q_\eta(c,T)}{S_\eta(0)-S_\eta(c)}-2\cos(2\Omega T).
 \label{eq:ratio}
\end{align}
Both differences are proportional to $\eta$ and, for the corresponding probabilities, to $\lambda^2$ at the order considered here. Hence the ratio does not depend on the coupling of the detector. Taking $T=2c_*+\delta/(2b)$ and $c=c_*+\xi/(2b)$, we have $2b(T-c-c_*)=\delta-\xi$. It follows that
\begin{equation}
 \lim_{h\to\infty}\mathcal R_\eta(c,T)
 =\frac{F_{g,p}(\delta-\xi)-1}{F_{g,p}(\xi)} ,
 \label{eq:ratioLimit}
\end{equation}
provided $G(\Omega)\ne0$ and $F_{g,p}(\xi)\ne0$. Equation~\eqref{eq:ratioLimit} is the third main result of this work. It shows that the same function which describes the dependence on the mean time also determines the error due to the omission of the single-pulse responses. The ratio becomes poorly determined when the measured denominator is small.

\section{Numerical results and discussion}\label{sec:numerics}

\begin{figure*}[t]
\centering
\includegraphics[width=.99\textwidth]{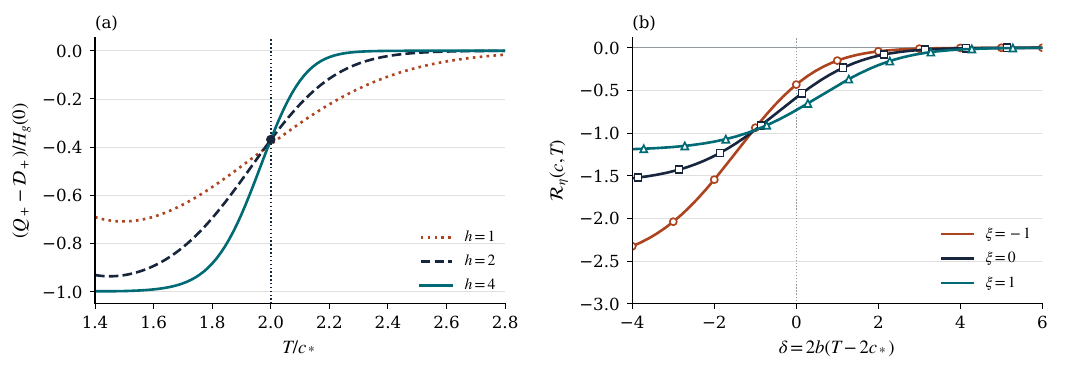}
\caption{(a) Contribution of the individual pulses at $c=c_*$ for $h=1$ (dotted), $2$ (dashed) and $4$ (solid). The point at $T/c_*=2$ gives $F_{g,3/2}(0)-1$. (b) Equation~\eqref{eq:ratio} at $h=4$ (symbols) and Eq.~\eqref{eq:ratioLimit} (curves). Circles, squares and triangles correspond to $\xi=-1,0,1$, respectively. We use the compact pulse and the parameters in Table~\ref{tab:data}.}
\label{fig:bias}
\end{figure*}

We are now ready to examine the above results numerically. We use the AdS radius as the unit of length and choose $A=2$, $\sigma/\ell=0.6$ and $\Omega\ell=0.8$, unless otherwise indicated. In this case $b\ell=1$ and $T_{\rm loc}\ell=1/(2\pi)$. The numerical method and its accuracy are described in \ref{app:numerics}.

\begin{table}[t]
\centering
\caption{Image contribution for Dirichlet boundary conditions at $A=2$, $\Omega\ell=0.8$ and $\sigma/\ell=0.6$. We use $c_*$ of Eq.~\eqref{eq:star}. The last column gives the fraction of $H_g(0)$ retained in the difference.}
\label{tab:data}
\small
\setlength{\tabcolsep}{3.2pt}
\begin{tabular}{lcccc}
\hline
Pulse & $h$ & $\Delta_g(0.5\ell)/\ell$ & $\Delta_g(c_*)/\ell$ & $\Delta_g(c_*)/H_g(0)$\\
\hline
Gaussian & 1 & $6.565\times 10^{-5}$ & $9.854\times 10^{-4}$ & 0.5938\\
 & 2 & $3.497\times 10^{-8}$ & $1.018\times 10^{-5}$ & 0.6265\\
 & 4 & $5.361\times 10^{-15}$ & $8.269\times 10^{-10}$ & 0.6280\\
\hline
Compact & 1 & $5.980\times 10^{-5}$ & $9.384\times 10^{-4}$ & 0.6005\\
 & 2 & $2.973\times 10^{-8}$ & $9.578\times 10^{-6}$ & 0.6303\\
 & 4 & $4.534\times 10^{-15}$ & $7.774\times 10^{-10}$ & 0.6316\\
\hline
\end{tabular}
\end{table}

In Fig.~\ref{fig:radius}(a) we display $\Delta_g(c)/\ell$ as a function of $r_h/\ell$. For each boundary condition the results for the fixed translation and for $c=c_*$ follow two exponential laws with different exponents. At $h=1$ the Dirichlet result for the Gaussian pulse at $c=0.5\ell$ is only $71.6\%$ of the value obtained from Eq.~\eqref{eq:fixed}, whereas at $h=3$ the corresponding value is $99.925\%$. In order to determine the exponent, we put $d_h=\Delta_g(c(h))$ and evaluate $\ln|d_4/d_5|/\pi$. For $c=0.5\ell$, $c_*/2$ and $c_*$, we obtain $2.500$, $1.998$ and $1.500$, respectively, for the Dirichlet case. The respective values for transparent conditions are $1.500$, $0.999$ and $0.500$. These results agree with the exponents $p+1$, $p+1/2$ and $p$ derived in Sec.~\ref{sec:scaling}.

In Fig.~\ref{fig:radius}(b) we compare the numerical results with Eq.~\eqref{eq:Fgauss}. At $c=c_*$ we obtain $F_{g,3/2}(0)=0.62804$ and $F_{g,1/2}(0)=0.30644$. Hence a translation by $c_*$ recovers about $63\%$ of the image contribution for Dirichlet conditions and about $31\%$ for transparent conditions. The transparent and Neumann cases give the same limiting ratio, although the leading Neumann contribution is twice as large. Varying $A$ from $1.25$ to $5$ changes the Dirichlet ratio from $0.59982$ to $0.64092$ through the dependence on $b\sigma$. Table~\ref{tab:data} shows that the compact pulse gives a similar result at the chosen energy gap. The gain with respect to a fixed translation is substantial. For $h=4$ the Gaussian image difference increases by a factor of $1.54\times10^5$ when the translation is increased from $0.5\ell$ to $c_*=6.630\ell$. However, the signal remains small in absolute terms. The maximum interference difference in probability at this order is only $1.65\times10^{-9}\lambda^2\ell$, which reflects the factor $\ee^{-3\pi h/2}$ of the leading image contribution.

We next consider the dependence on the pulse separation. As shown in Fig.~\ref{fig:bias}(a), for $h=4$ the ratio $(Q_+-\D_+)/H_g(0)$ is $-0.9973$, $-0.3684$ and $-8.44\times10^{-5}$ for $T/c_*=1.5$, $2$ and $2.5$, respectively, in agreement with Eq.~\eqref{eq:bias}. Although the detector is switched off near $\tau=0$ in all three cases, omitting the individual responses in the first case introduces an error almost equal in magnitude to $H_g(0)$. A further test follows from varying both the mean time and the separation. We show in Fig.~\ref{fig:bias}(b) the predictions of Eq.~\eqref{eq:ratioLimit} together with the finite-radius results obtained from the image sum. For $\delta=0$ and $h=4$, we find $\mathcal R_\eta=-0.43152$, $-0.58320$ and $-0.73108$ at $\xi=-1,0$ and $1$, respectively. The maximum absolute deviation from the limiting curves at the sampled points is $3.4\times10^{-5}$ or less.

Three remarks are in order. The first one concerns the normalization by $H_g(0)$, which needs special care for a compact pulse. At a zero of $G(\Omega)$ the leading constant in Eq.~\eqref{eq:level} vanishes. Keeping the next term in Eq.~\eqref{eq:pairlarge} and using Eq.~\eqref{eq:moment}, we find $H_g(0)=-L_p\,p(A-1)|G(\Omega+\ii b)|^2/X_h+O(L_p\ee^{-2\pi h})$. For the pulse in Eq.~\eqref{eq:bump} we obtain a zero at $\Omega\ell=3.99250033$. For Dirichlet conditions Eq.~\eqref{eq:M} then gives $\mathcal M_{g,3/2}(0)/\ell^2=-0.00271136$, whereas the numerical result at $h=4$ is $\Delta_g(c_*)/(L_p\ell^2)=-0.00271174$. Hence the sign of the image difference can change with the gap, and in this region one should use $\Delta_g$ directly.

The second remark is that the detector must preserve its phase between the two interactions, since a Gaussian uncertainty $s_T$ in the half-separation $T$ multiplies $\D_\eta(c,T)$ by $\exp(-2\Omega^2s_T^2)$ on average. Moreover, the number of detectors required at a given significance scales as $|\Delta_g|^{-2}$, so that the change from a fixed $c$ to $c=c_*$ reduces its exponential dependence from $\ee^{2(p+1)\pi h}$ to $\ee^{2p\pi h}$ for generic gaps.

Finally, the time dependence in Eq.~\eqref{eq:consistency} alone does not uniquely determine the topology. For example, a classical field $\varphi_{\rm c}\cos(\nu\tau)$ along the trajectory with $\langle\varphi_{\rm c}\rangle=0$ adds a term proportional to $\cos(2\nu a)\,G(\Omega-\nu)G(\Omega+\nu)$ to $H_g(a)$ for an even pulse, which also satisfies Eq.~\eqref{eq:consistency}. However, its periodic dependence on the mean time differs from the plateau of $H_g(a)$ and its disappearance around $c_*$. Attributing the signal to the topological image term therefore requires a specified field state and a test of the predicted dependence on both the mean time and the horizon radius, for which Eq.~\eqref{eq:ratioLimit} can be used.

\section{Conclusions}\label{sec:conclusions}

In the present work, we have investigated how a static quantum detector outside the horizon can detect the orientation-reversing identification which turns the BTZ black hole into a non-orientable spacetime with a single exterior. Since the exterior regions of the two spacetimes are isometric, the identification enters the response only through an image term of the two-point function which depends on the sum of the proper times. The observable we have considered is the change of the excitation probability under a translation of a finite interaction in proper time. It vanishes identically on the BTZ black hole, so that it isolates the image term without any knowledge of the BTZ response.

Our results can be summarized as follows. Firstly, for two successive interactions the interference term is related exactly to the mean-time difference of the single-interaction responses. Secondly, the signal is exponentially small for a large black hole, since the geodesic which joins the detector to its image has a length of about half the circumference of the horizon. A translation by a fixed proper time eliminates the leading image contribution together with the stationary background, which costs a further factor $\ee^{-\pi h}$. The leading dependence is recovered for the translation $c_*$, whose exterior time approaches $\pi\ell/2$ and does not depend on the horizon radius. Thirdly, the same scaling function determines the fraction of the image contribution recovered and the accuracy of the measurement with two pairs alone, and Eq.~\eqref{eq:ratioLimit} gives a quantitative test of this relation without requiring the normalization of the detector coupling.

These results lead to a simple physical picture. In the state considered, a single short interaction distinguishes the non-orientable BTZ spacetime from the BTZ black hole only during the exterior time $|t|\lesssim\pi\ell/2$ around the surface of time symmetry, and only by an amount which decreases exponentially with the horizon radius. In the boundary theory this is the time in which light covers a quarter of the boundary circle. Outside this interval the difference survives in the correlation between early and late times, even when the response to either pulse separately approaches that of the BTZ black hole. This requires a measurement which preserves the phase of the detector and begins before this surface. An observer who arrives later finds a stationary response, so that the identification remains hidden. The present results apply to the identification in Eq.~\eqref{eq:J}, to the eternal geometry and to the quantum state induced on the quotient spacetime. It would be interesting to apply the mean-time difference to single-exterior black holes in higher dimensions~\cite{Ng2017}, to the correlations between two detectors~\cite{harvest,HDM}, and to the crosscap state of the boundary theory~\cite{GR,MR,WY}, whose two-point function has the same structure~\cite{LMR}. We leave these issues for future work.

\section*{Acknowledgements}

P.~Khumma gratefully acknowledges the financial support provided by the DPST (Development and Promotion of Science and Technology Talents Project) Scholarship. N.~Lunrasri is supported by National Research Council of Thailand (NRCT) : (Contract No. N41A680320). N.~Autthisin is supported by the Research Capability Enhancement Program through a graduate student scholarship from the Faculty of Science, Khon Kaen University, which is gratefully acknowledged. D.~Samart has also received funding support from the Fundamental Fund of Khon Kaen University.

\section*{Declaration of generative AI and AI-assisted technologies in the manuscript preparation process}

During the preparation of this work, the authors used Claude (Anthropic) and ChatGPT (OpenAI) to check the derivations and numerical results, to assist with the literature search, and to improve the organization and language of the manuscript. After using this tool, the authors reviewed and edited the content as needed and take full responsibility for the content of the published article.

\appendix
\section{Numerical evaluation of the image sums}\label{app:numerics}

We perform the integration in Eq.~\eqref{eq:gauss} by means of Gauss--Hermite quadrature. For the compact pulse we use Gauss--Legendre quadrature in both variables in Eq.~\eqref{eq:H}. For large values of $h$ the two terms in $\Delta_g(c)$ can be nearly equal. We therefore take the difference of the image kernels before integration, using $K_1(D)=2/[\sqrt{D(D+2)}\,(\sqrt D+\sqrt{D+2})]$ for Dirichlet conditions and $\bar D_n(2c+x+y)-\bar D_n(x+y)=2(A-1)\sinh(bc)\sinh[b(c+x+y)]$, where $x$ and $y$ are the pulse offsets of Eq.~\eqref{eq:H}. For a sum truncated after $N$ pairs, Eq.~\eqref{eq:bound} and the inequality $K_\zeta(D)\leq k_{\rm b}D^{-p}$ give
\begin{align}
 |H_g(a)-H_g^{(N)}(a)|&\leq 2 C_0 k_{\rm b}\|g\|_1^2
 \left(\frac{2}{A-1}\right)^p\notag\\
 &\quad\times\frac{\ee^{-(2N+1)p\pi h}}{1-\ee^{-2p\pi h}},
 \label{eq:tail}
\end{align}
where $k_{\rm b}=1$ for Dirichlet and $2$ otherwise. For the difference of two responses, we use twice the bound in Eq.~\eqref{eq:tail}. We varied $N$ from 6 to 10 and the integration order from 96 to 128 independently. For $h=1,2,\ldots,5$, the relative changes in $\Delta_g(0.5\ell)$ and $\Delta_g(c_*)$ were below $10^{-10}$ for both pulses and all three boundary conditions. For the Gaussian at $h=1,2,3$, an independent adaptive integration of the original difference agreed to within $10^{-6}$ in relative terms.

\bibliographystyle{elsarticle-num}
\bibliography{btz}
\end{document}